\documentclass[a4paper,fleqn]{cas-sc}
\usepackage[numbers]{natbib}
\usepackage{amsfonts}
\usepackage{amsmath}
\usepackage{mathrsfs}
\usepackage{amssymb}
\usepackage{graphicx}
\usepackage{lipsum} 
\usepackage[T1]{fontenc}
\usepackage{epstopdf}
\usepackage{bm}
\usepackage{color}

\def\tsc#1{\csdef{#1}{\textsc{\lowercase{#1}}\xspace}}
\tsc{WGM}
\tsc{QE}
\tsc{EP}
\tsc{PMS}
\tsc{BEC}
\tsc{DE}

\newcommand{\br}{{\bm r}}

\newcommand{\rev}[1]{\textcolor{black}{#1}}

\begin{document}

\let\WriteBookmarks\relax
\def\floatpagepagefraction{1}
\def\textpagefraction{.001}
\shorttitle{Solitons and vortex solitons}
\shortauthors{C. Wang et~al.}

\title[mode = title]{Solitons and vortex solitons in Bose-Einstein condensates in cavity-induced moir\'e lattices.}  

\author[1,2]{Chenhui Wang}

\credit{Conceptualization, Methodology, Software, Data analysis, Writing - Original draft preparation}

\author[1]{Yongping Zhang}
\ead{yongping11@t.shu.edu.cn}
\credit{Conceptualization, Software, Methodology,  Writing - Original draft preparation, Supervision}

\author[2,3]{Vladimir V. Konotop}
\ead{vvkonotop@ciencias.ulisboa.pt}

\credit{Conceptualization, Methodology, Writing - Original draft preparation, Supervision}

\affiliation[1]{organization={Institute for Quantum Science and Technology, Department of Physics,  Shanghai University},
                postcode={200444},  
                city={Shanghai},
                country={China}}
 \affiliation[2]{organization={Centro de F\'{i}sica Te\'orica e Computacional, Faculdade de Ci\^encias, Universidade de Lisboa},
 addressline={Campo Grande, Ed. C8},
                postcode={1749-016},  
                city={Lisboa},
                country={Portugal}}
 \affiliation[3]{organization={Departamento de F\'{i}sica, Faculdade de Ci\^encias, Universidade de Lisboa},
 addressline={Campo Grande, Ed. C8},
                postcode={1749-016},  
                city={Lisboa},
                country={Portugal}}
\cortext[cor1]{Corresponding authors}





\begin{abstract}
We investigate nonlinear localized states in a two-dimensional Bose-Einstein condensate coupled to an optical cavity, where a light-induced moiré lattice is formed through the interplay between a cavity-mediated dynamical lattice and an externally imposed optical lattice. The resulting quasiperiodic structure combines competing spatial scales with cavity-induced nonlocal nonlinear interactions. We find the localization-delocalization transition and bistability of stable fundamental and vortex nonlinear modes supported solely by the cavity-generated moiré potential. We also examine the existence and stability of fundamental and vortex solitons in the presence of additional short-range s-wave interactions. The results demonstrate that the interplay between quasiperiodicity, nonlocal cavity feedback, and nonlinearity strongly affects the localization and stability properties of the nonlinear states. Finally, we propose a robust preparation scheme to dynamically excite vortex states.  
\end{abstract}

 \begin{highlights}
 \item Two-dimensional moir\'e lattice generated via light--matter interactions as a mechanism to produce localized atomic clouds within an optical cavity, is proposed.
\item For both two-dimensional fundamental modes and vortex solitons, the localization--delocalization transition, mobility edge, and emergence of bistability are characterized.
  \item A preparation scheme for dynamical excitation of soliton vortices is proposed.
\end{highlights}


\maketitle

\section{Introduction}

Bose–Einstein condensates (BECs) in optical cavities provide a natural platform for implementing and studying strong light–matter interactions and collective quantum phenomena emerging from them~\cite{Reviewc2,Reviewc1}. In these systems, atoms experience both the externally imposed potential (when exist) and the cavity-mediated dynamical potential generated by photon backaction. Unlike conventional static optical lattices (OL), the intracavity field is determined self-consistently by the atomic density distribution, giving rise to effective long-range interactions and nonlocal nonlinear effects~\cite{Defenu2023}.  

When the cavity field and the external OL possess incommensurate wavelengths, the effective potential experienced by the atoms becomes quasiperiodic (and, in more general settings, aperiodic). In one-dimensional (1D) configurations, the interplay between such quasiperiodic potentials and cavity-assisted nonlocal interactions has been previously investigated in~\cite{Zhou2011,Rojan2016,Major2018,Gil2026}. A key consequence of these potentials for sufficiently large amplitudes is the emergence of matter-wave localization. Experimentally localization of matter waves, although not coupled to cavity modes, loaded in a quasiperiodic potential has been observed in~\cite{Roati2008,Luschen2018,Wang2022e}. 

The situation becomes more intricate in two-dimensional (2D) configurations, where moiré lattices can be created by the interference of laser beams. Such settings received particular attention in optical applications in photorefractive crystals~\cite{Wang2020} and in Bose–Einstein condensates (BECs)~\cite{Meng2023}, where they show to be a versatile platform for investigating nonlinear phenomena in two dimensions such as threshold-less excitation of two-dimensional solitons~\cite{Fu2020} and vortex solitons~\cite{Ivanov2023}.  

Localization of matter waves (unaffected by cavity modes) in 2D incommensurate moiré lattices, was theoretically predicted in~\cite{Huang2016}. Experimentally, it was observed in quasicrystalline geometry~\cite{Sbroscia2020}. In~\cite{Mivehvar2019}, it was shown that the cavity field itself can be used to create quasicrystal potential for atoms loaded in a cavity, where the localization is achieved without use externally imposed optical potential. 

To date, the 2D configuration of BECs coupled to an optical cavity has remained largely unexplored. This setting poses a number of fundamental questions relevant to solitons in strongly nonlocal media~\cite{Malomed2022s, Mihalache2024}, including the determination of their spatial profiles, localization properties and spatial distributions, which have previously been investigated in continuous one-dimensional (1D) quasi-periodic potentials~\cite{Zezyulin2022,Konotop2024,Gil2026} and in 2D moiré lattices~\cite{Ivanov2025}. In particular, the existence and dynamical stability of matter-wave vortices coupled to the cavity field remains an open problem.

In contrast to BECs loaded into external (periodic or aperiodic) potentials—where one typically obtains continuous families of stationary solutions parametrized by the atom number (or, equivalently, by an effective nonlinearity)—in an optical-cavity setting each stationary state of a BEC exists only for a specific value of the cavity field. Owing to the coupled atom–photon dynamics, the system is intrinsically nonlinear even in the absence of two-body atomic interactions, which can substantially influence the stability of the supported modes. To date, the corresponding properties in 2D configuration have not been systematically investigated.

In particular, it is known that periodic potentials can stabilize solitons and vortices \cite{Yang2003,Baizakov2004,Sakaguchi2014} (see also~\cite{Malomed2019s} and references therein). In quasiperiodic and moiré-type lattices, the absence of translational symmetry and the presence of competing length scales substantially modify the localization and dynamical properties of 2D solitons~\cite{Fu2020} and vortex solitons~\cite{Ivanov2023}. These effects are expected to become even more pronounced in cavity-mediated atomic interactions, where dynamical backaction introduces nonlocal nonlinear coupling~\cite{Landig2016}.

The goal of this paper is to address the above issues of the existence and stability of 2D nonlinear solitons and vortex solitons in a BEC coupled to the cavity photons.  The organization of the paper is as follows. In Sec.~\ref{Model}, we derive the model describing a light-induced moir\'e lattice in a 2D cavity-BEC system. In Sec.~\ref{modes}, we introduce the mobility edge and then investigate the corresponding localized fundamental and vortex states, as well as the bistability, in Sec.~\ref{bistability}. 
In Sec.~\ref{soliton}, we systematically analyze nonlocal solitons in an incommensurate lattice with different pumping rates, while the case in a commensurate lattice is addressed in Sec.~\ref{sec:com}. In Sec.~\ref{sec:vortex}, a preparation scheme of the vortex mode is proposed, and the conclusions are summarized in Sec.~\ref{conclution}.

\section{Model}
\label{Model}

The system considered in this work comprises two identical linear Fabry–Pérot cavities lying in the same plane, sharing a common center, and oriented orthogonally to one another \rev{[see the schematics in Fig.~\ref{fig:one} (a)]}. A BEC containing $N$ atoms is loaded into the so created 2D cavity and is coupled to a the cavity modes (excited at the same frequency). In addition, two classical coherent laser beams generate two mutually orthogonal standing-wave optical lattices that are rotated with respect to the cavity-mode axes by a twist angle $\theta$. The cavity-induced optical potential $U(\br)$ and the external OL potential $V(\br)$, characterized by the relative twist angle $\theta$, jointly produce an effective moiré potential experienced by the condensate.

Within the mean-field approximation, the condensate dynamics are described by the (dimensionless) macroscopic wave function $\Psi(\br,t)$ with $\br=(x,y)$, while the intracavity field is represented by the complex-valued cavity-mode amplitude $\alpha(t)$. The coupled evolution equations~\cite{Reviewc1,Reviewc2} in the dimensionless units are given by the 2D Gross–Pitaevskii equation (GPE)  
\begin{align}
    i\partial_{t}\Psi= H\Psi+gN|\Psi|^2\Psi, 
        \label{GPE}
\end{align}
where the single-particle Hamiltonian reads
\begin{align}
\label{H}
    H=-\frac{1}{2}\nabla^2+ |\alpha|^2U(\br)  +V(\br),
\end{align}
with $\nabla=(\partial_x,\partial_y)$, and $g$ denoting the effective two-body interaction strength, and by the equations for the cavity field
\begin{align}
\label{alpha}
    i\partial_{t}\alpha = N\alpha\int_S U(\br)|\Psi|^2\, d\br+i\eta - (\Delta_c+i\kappa)\alpha,
\end{align}
where $\Delta_c$ is the detuning between the pump-laser frequency and the cavity-mode frequency, $\kappa$ is the cavity decay rate, and $\eta$ denotes the cavity pumping rate.
 
In the following, we restrict our analysis to noninteracting atoms ($g=0$) and to atoms with attractive interactions ($g<0$), corresponding to a negative $s$-wave scattering length $a_s<0$. In the chosen units, the BEC wave function $\Psi$ is normalized to one: 
\[
\int_S |\Psi(\mathbf{r})|^2\, d\mathbf{r} = 1,
\]
where $S$ denotes the area of the cavity (or, for the estimates below, the full space $\mathbb{R}^2$).

To be specific, we consider 
\begin{align}
  U(\br)=U_0 u(\br), \quad u(\br)=\sin^2x+\sin^2y. 
\end{align}
Here $U_0$ is the depth of the single-photon lattice. For creating a moiré lattice where the two sublattices have the same geometry (2D square Bravais lattice) we consider the external OL in the form 
\begin{align}
    V(\br)= V_0 u(R(\theta)\br),
\end{align}
where $V_0$ is the lattice depth and $R(\theta)$ is the operator of 2D rotation by the angle $\theta$. The superposition of two square sublattices $|\alpha|^2U(\br) $ and $V(\br)$ creates light-induced moir\'e lattice. Once the twist angle satisfies $\theta=\arctan(a/b)$ for a Pythagorean triple $(a,b,c)$ where the positive integers $(a, b, c)$ share no common divisor other than 1, then such 
angles are Pythagorean and the moir\'e lattice is periodic. Otherwise, one obtains an incommensurate moiré potential~\cite{Huang2016, Fu2020, Ivanov2023}, which is of our main interest here. \rev{We note that, although the proposed model assumes ideal OLs and therefore neglects potential laser-beam intensity and phase fluctuations as well as other sources of stochastic perturbations, such effects in the present context are not expected to exceed the level of imperfections typically encountered in standard OL implementations. Consequently, they can be controlled effectively within existing experimental capabilities. Nevertheless, the interplay between quasiperiodicity and genuine randomness in cavity-based systems remains an interesting and largely unexplored problem, remaining outside of the scope of this paper. }

Time and coordinates in the above dimensional model (\ref{GPE}), (\ref{alpha}), are given in the units of $1/\omega_R=\hbar/(2E_R)$ and $1/k_c$, respectively, where $E_R=\hbar^2k_c^2/2m$ is the recoil energy associated with the cavity mode, $m$ is the atom mass, and $k_c$ is the wave number of the intracavity lattice. All cavity parameters in (\ref{alpha}) are measured in units of $\omega_R$. The orders of magnitude of the above dimensionless quantities in the numerics below, can be estimated on the basis of the reference parameters used in experimental settings with $^{87}$Rb  atoms~\cite{Ritter2009,Landig2016,Landini2018,Kroeze2018,Mivehvar2019,Greve2022,Yan2023,Luo2025}  with $k_c= 8\mu$m$^{-1}$, $E_R\simeq2.2\times10^{-30}$J, $ \omega_R\simeq42$kHz, $\mathcal{G}_0=2\pi\times14.1\text{MHz}$ being the strength of the atom-cavity coupling, $\Delta_a=2\pi\times 58$GHz being the detuning between the pump-laser and the atomic transition frequencies. While we estimate that $U_0=\mathcal{G}_0^2/(\omega_R\Delta_a)=2$ ($\sim84$kHz in physical units), $\kappa=195$ ($\sim2\pi\times1.3\text{MHz}$ in physical units), $\eta=195$ ($\sim2\pi\times1.3\text{MHz}$ in physical units), $\Delta_c=2000$ ($\sim2\pi\times13\text{MHz}$ in physical units), and $V_0=3$ ($\sim0.13$MHz in physical units).  The depth of the OL $V_0$ and the cavity pumping rate $\eta$ are left here as free control parameters that can be tuned.

For the nonlinear coefficient, we have $g=a_s (8m\pi \omega_z/\hbar)^{1/2}$, and $\omega_z$ is the frequency of the trap in the $z$ direction, thereby constraining the condensate to a quasi-two-dimensional, pancake-like geometry. The strength and sign of interatomic interactions $g$ can be changed by means of the Feshbach resonance~\cite{Chin2010}. In numerical simulations dealing with interacting atoms we will fix $g=-10^{-3}$ obtained for $^{87}$Rb atoms with the scattering length $a_s\simeq -0.2\,$nm~\cite{Chin2010,FB1,FB2,FB3,FB4} when the transverse linear oscillator frequency is given by $\omega_z=2\pi\times150$Hz.

Our primary aim is to characterize the spatially localized eigenstates sustained by the induced moiré potential. To this end, we employ the stationary ansatz $\Psi(\br,t)=\psi(\br)e^{-i\mu t}$, where $\mu$ denotes the chemical potential, and we impose $\partial_t\alpha_0=0$. Under these assumptions, the governing equations reduce to the following time-independent nonlinear eigenvalue problem:
\begin{align}
    \label{GPEs}
    \mu\psi=  -\frac{1}{2}\nabla^2\psi+ \big[|\alpha_0|^2U(\br)  +V(\br)\big]\psi+gN|\psi|^2\psi. 
\end{align}
Here, the dimensionless intracavity intensity (photon number) of the stationary cavity field is given by
\begin{align}
    |\alpha_0|^2 = \frac{\eta_0^2}{\big(\Delta_0-NU_0I[\psi]\big)^2+1},
    \label{alpha02}
\end{align}
where the functional
\begin{align}
\label{I}
    I[\psi] =\frac{1}{\kappa}\int_S u(\br)|\psi|^2 \, d\br,
\end{align}
quantifies the spatial overlap between the condensate density $|\psi|^2$ and the cavity-mode profile $u(\br)$ over the domain $S$. Finally, for the sake of convenience, we further rescale the cavity parameters by $\kappa$, i.e., $\Delta_0=\Delta_c/\kappa\sim10$ and $\eta_0=\eta/\kappa\sim1$.

\section{Localized delocalized transition and mobility edge}
\label{modes}

We begin by analyzing the properties of the eigenstates supported by light-induced moiré lattices in the absence of direct two-body interactions, that is, at vanishing scattering length $a_s = 0$, i.e., $g = 0$. In contrast to externally imposed “conventional” moiré lattices, where the eigenmodes are strictly linear single-particle states, the cavity configuration features strong atom–photon coupling, which induces a back-action of the atomic medium on the cavity field that depends explicitly on the spatial atomic density. This feedback mechanism effectively generates nonlocal interatomic interactions and thus gives rise to intrinsically nonlinear phenomena even at $g = 0$. Such a setup constitutes a 2D generalization of the 1D system investigated in~\cite{Gil2026}.

Thus, now we consider the eigenvalue problem 
\begin{align}
\label{eigH0}
    H_0[\psi]\psi=\mu\psi,
\end{align}
where
\begin{align}
\label{H0}
    H_0[\psi]= -\frac{1}{2}\nabla^2+V(\br)+|\alpha_0|^2U(\br). 
\end{align}
As a formal definition of a localized state in an infinite space, $\psi$, we use the existence of its $L^2$ norm: $\|\psi\|^2:=\int_{\mathbb{R}^2} |\psi|^2d\br$. \rev{As a practical (numerical) criterion for localization, we adopt the condition that the characteristic width of the mode, $\chi$, defined as the inverse participation ratio (IPR):
\begin{align}
\label{IPR}
 \chi=\int_S |\psi|^4 \, d\br,
\end{align}
is small compared with the area of the cavity $L^2$ (which is of the order of the area of the BEC cloud):
\begin{align}
    \chi \ll L^2.
\end{align}
 }

\begin{figure}
    \centering
    \includegraphics[width=1\textwidth]{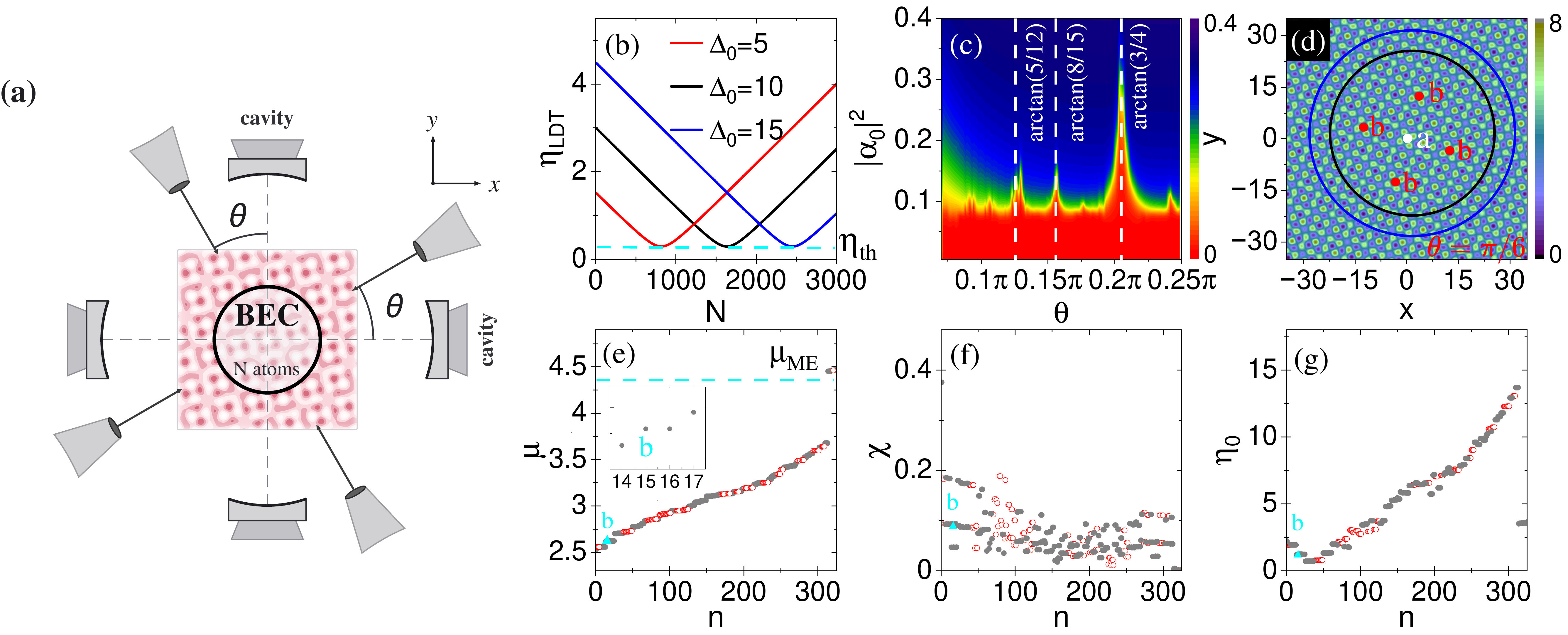}
    \caption{\rev{Sketch of the coupled BEC-cavity system and} characteristics of nonlinear modes in the absence of two-body interactions ($g=0$).  \rev{(a) Schematic representation of a BEC comprising $N$ atoms confined within two identical, mutually orthogonal linear cavities, and interacting with two orthogonal standing-wave fields generated by classical laser beams that are rotated by a twist angle $\theta$ relative to the cavity axes.} (b) Dependence of $\eta_{\mathrm{LDT}}$ on the number of atoms $N$. The light-cyan dashed line indicates  $\eta_{\text{th}}$, below which all eigenstates are delocalized. For the three curves shown, the minimum of $\eta_{\rm LDT}$ coincides with $\eta_{\rm th}$ and is attained for $N_0 = 817$ (red line), $N_0 = 1635$ (black line), and $N_0 = 2452$ (blue line), respectively. (c) IPR (color encoded) of the fundamental mode ($n=1$) versus $|\alpha_0|^2$ and $\theta$. The white vertical dashed lines denote the angles $\theta=\arctan(a/b)$ for three Pythagorean triples $(a,b,c)$ with the smallest hypotenuse $c$ (which determines the area of the primitive cell of the corresponding periodic approximant).  (d) Light-induced moiré lattice for $|\alpha_0|^2 = 0.5$, $\theta = \pi/6$, and $N=2000$. The effective areas are indicated by circumferences of radius $R = 8\pi$ (black) and $\tilde{R} = 10\pi$ (blue). Solid points labeled ``a” and  ``b” mark the positions of the maxima of the distributions shown in Figs.~\ref{fig:two}(a) and \ref{fig:two}(b), respectively.    (e)  $\mu$, (f) IPR, and (g) parameter $\eta_0$ for 234 modes (gray solid circles) located within the effective area bounded by the black circumference. The 132 red empty circles correspond to localized modes whose centers lie in the annular region between the black and blue circumferences, so that the entire set of points in panels (e)–(g) represents modes localized within the larger effective area (bounded by the blue circumference). In (e), the light-cyan horizontal dashed line indicates the ME, and the inset shows a magnified view of $b_{14-17}$ with vertical axis scale interval $5\times10^{-6}$. In panels (e)–(g), the cyan solid triangles labeled “b” correspond to the vortex mode depicted in Fig.~\ref{fig:two}(b).  Unless stated otherwise, we fix $U_0 = 2$, $V_0 = 3$, and $\Delta_0 = 10$ throughout this and all subsequent figures. In panels (e)–(g) we set $N = 2000$.}
    \label{fig:one}
\end{figure}

Two conclusions readily follow from (\ref{eigH0}), (\ref{H0}). First, there is a threshold pumping rate, $\eta_{\rm th}$ below which, i.e., at $\eta_0<\eta_{\rm th}$, there exist no localized states independently on the number of atoms in the cavity (provided that all other parameters remain unchanged). Indeed, since $|\alpha_0|^2\leq \eta_0^2$ for sufficiently small  $\eta_0^2$, the depth of the sublattice induced by backaction is small enough prohibiting the existence of the localized states (see e.g.~\cite{Huang2016}). For $\eta_0\geq \eta_{\rm th}$ the existence of localized states depends on the number of atoms. Following the terminology used in the case of linear waves in moiré lattices, the value of the pump rate at which appears the very first localized state (at a given $N$) will be called localization-delocalization transition (LDT) and denoted by $\eta_{\rm LDT}(N)$.   Thus, at weak pumping $\eta_0<\eta_{\rm LDT}(N)$ no localized states exist in the system and at $\eta_0>\eta_{\rm LDT}(N)$ there exists at least one localized state. Clearly, for $\Delta_0>0$, one obtains  $\eta_{\rm th}=\eta_{\rm LDT}(N_0)$ where $N_0=\Delta_0/U_0I[\psi_1]$ where $\psi_1$ is the  localized ground state. For the moiré lattice considered here, in Fig.~\ref{fig:one} (b) we illustrate $\eta_{\rm th}$ (dashed cyan line) as well as three typical curves $\eta_{\rm LDT}(N)$ for different detuning $\Delta_0$.

The second conclusion that follows from (\ref{eigH0}), (\ref{H0}) is that there is a critical number of atoms $N_{\rm c}$ above which no localized BEC wavepackets can be created. This is argued as above, by the fact that the amplitude of the backaction potential goes to zero at $N\to \infty$.

If the pumping strength is sufficiently large, $\eta_0>\eta_{\rm LDT}$ for a given $N$, multiple localized lowest-energy states may exist. However, these states become delocalized once their chemical potentials exceed a mobility edge (ME). We note that more than one ME may be present when localization of higher-energy modes is also possible. In this work, we restrict our analysis to the lowest-energy modes that lie below the lowest ME. 

The Hamiltonian (\ref{H0}), \(H_0[\psi]\), is nonlinear because it depends explicitly on the eigenmodes \(\psi_n\). Nevertheless, for a fixed value of \(|\alpha_0|^2\), the eigenstates \(\psi_n\) of the problem
\(
\mu_n \psi_n = H_0[\psi_n]\psi_n
\)
and their corresponding IPRs \(\chi_n\), defined in~(\ref{IPR}), can be determined in an effectively linear fashion. To achieve this, one must adjust the pump amplitude \(\eta_0(\psi_n)\) individually for each mode \(\psi_n\), such that the quantity \(|\alpha_0|^2\) entering (\ref{H0}) remains constant. This yields   
\begin{align}
    \label{eta_0}
    \eta_0=|\alpha_0|\sqrt{(\Delta_0-NU_0I[\psi_n])^2+1}.
\end{align}

Since in all numerical simulations we consider a finite cavity of square geometry with linear dimensions $L \times L$, the total number of localized modes is finite. In particular, we employ a square domain of size $L = 40\pi$, centered at the origin $\br = 0$, and impose vanishing boundary conditions on its perimeter. The finiteness of the domain ensures a discrete spectrum, which allows us to index the corresponding eigenstates in ascending order of their chemical potentials, $\mu_1 \leq \mu_2 \leq \dots$, with an arbitrary ordering chosen within each degenerate subspace.

Owing to the dihedral symmetry group $D_4$ underlying the Hamiltonian~(\ref{H}), the analysis can, without loss of generality, be restricted to twist angles $\theta \in [0,0.25\pi]$. In Fig.~\ref{fig:one}(c), we present the dependence of $\chi_1$ of the lowest mode $\psi_1$ on  $|\alpha_0|^2$ and $\theta$. The observed behavior is consistent with the general trend reported for Pythagorean moiré lattices~\cite{Fu2020}, where lower-order Pythagorean angles (characterized by smaller values of $c$) possess smaller primitive cells, requiring a larger amplitude of the induced lattice to localize the states in the vicinity of those Pythagorean angles, as shown in Fig.~\ref{fig:one}(c). In contrast, the enlarged primitive cells associated with higher-order Pythagorean angles make the corresponding resonances progressively weaker.

In Fig.~\ref{fig:one} (e), (f), and (g) we present, respectively, the “linearized” spectrum obtained by this procedure, the associated IPR, and the required external pump amplitude. Because each point in panels (e) and (f) corresponds to a mode that requires a specific pump value, these modes cannot be excited simultaneously, in contrast to the situation in a conservative system. For any given \(\eta_0\) in Fig.~\ref{fig:one}(g), only a single corresponding localized mode can be excited.

Characteristics of localized (i.e., \(L^2\)-integrable) modes must be independent of the total area \(S\) employed in their numerical analysis; in other words, each such mode should become independent of \(S\) in the limit \(S \to \infty\). At the same time, the indexing of modes does depend on the specific value of \(S\) (or equivalently on \(L\)), since an increase in \(S\) leads to an increase in the total number of localized modes. Moreover, in numerical simulations some modes may appear localized in the vicinity of the system boundary, thereby constituting a numerical artifact rather than genuine localization induced by aperiodicity. 

However, it was demonstrated in Ref.~\cite{Ivanov2025} that, for a sufficiently large area \(S\), one can choose a subdomain \(S_R \subset S\), hereafter referred to as the {\em effective area}, with radius \(R<L/2\) and centered at \(\br=0\), as illustrated by the black circumference in Fig.~\ref{fig:one}(d). All modes localized within this effective area remain practically unchanged in the limit \(S\to\infty\) and are therefore unaffected by boundary effects, which in turn enables an unambiguous mode numbering.

In parallel, the described approach raises an additional question: to what extent can one reliably determine the genuine ME, assuming it exists, of an infinite moiré lattice when only a finite spatial domain is available, given that additional, previously neglected modes may influence its position?  To investigate this issue, we considered an enlarged circular domain of radius $\tilde R$, with $R<\tilde{R}<L/2$, and computed the chemical potentials and IPRs of modes confined within this extended region [blue circumference in Fig.~\ref{fig:one}(d)]. The chemical potentials for modes within the radius $R=8\pi$ are indicated by solid gray circles, whereas those for modes located outside this circle but inside $\tilde{R}=10\pi$ are represented by open red circles in Fig.~\ref{fig:one}(e).

Although the ME in two-dimensional moiré lattices is not sharply defined (see also Ref.~\cite{Ivanov2025}), it can be practically identified at the energy corresponding to the lowest extended (or, eventually, critical) state. In our calculations, this threshold occurs at $\mu=\mu_{\text{ME}}\approx 4.36$, associated with mode $n=310$ [see Fig.~\ref{fig:one}(e)]. All localized states in the annular region $R<r<\tilde R$ lie below $\mu_{\text{ME}}$ (dashed cyan line). Consequently, due to the quasi-homogeneous spatial distribution of eigenstates, enlarging the region in which localized states are examined does not produce a qualitative shift of the ME, provided that the initial domain is sufficiently large. This conclusion is corroborated by the IPR analysis in Fig.~\ref{fig:one}(f): all modes with $\mu<\mu_{\text{ME}}$ and residing in the annulus between the blue and black circumferences exhibit localized character.

In Fig.~\ref{fig:one}(g), we observe that, for localized modes below the ME, a stronger pumping strength $\eta_0$ is generally required for higher-order modes with larger quantum numbers $n$. This behavior can be attributed to the fact that states with larger chemical potentials $\mu$ [see Fig.~\ref{fig:one}(e)] necessitate higher amplitudes of the external potential in order to achieve confinement around a local minimum of the potential, in the vicinity of which these states are localized. However, this dependence is not strictly monotonic, due to the contribution of nonlocal interactions described by the term $I[\psi_n]$ in Eq.~(\ref{eta_0}). At the ME, by contrast, we observe a pronounced drop in $\eta_0$, which occurs because delocalized modes are pumped in a quasi-homogeneous manner along the entire spatial extent of the cavity, in contrast to the effectively finite pumping domains required in the case of localized modes.

\section{Localized modes and bistability}
\label{bistability}

\begin{figure}
    \centering
    \includegraphics[width=1\textwidth]{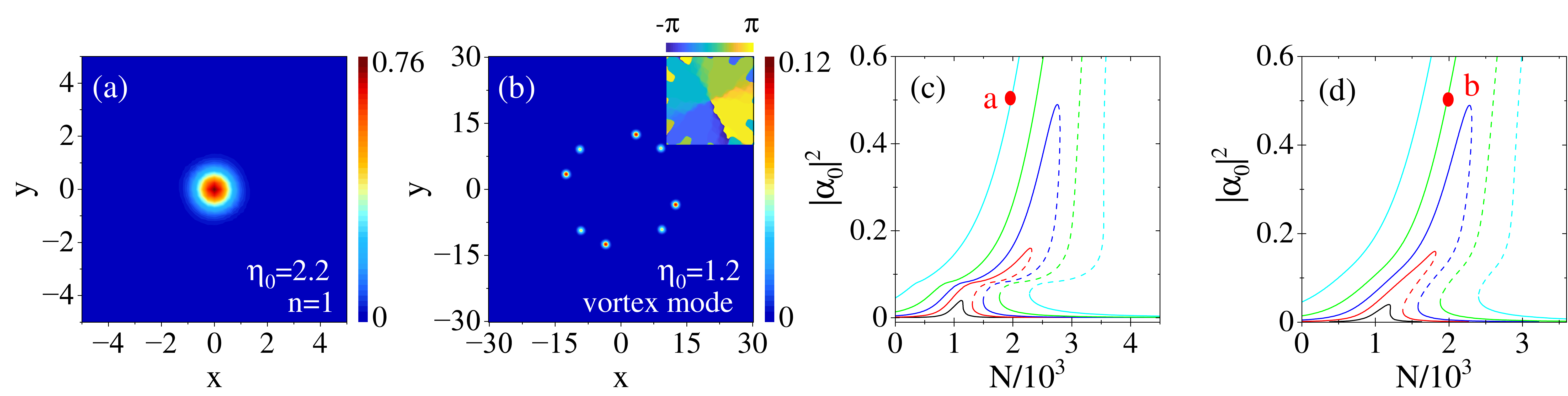}
    \caption{Density distribution and branches of nonlinear modes at $\theta=\pi/6$ in the absence of inter-atomic interactions ($g=0$).  (a) The fundamental mode $\psi_1$ and (b) typical vortex mode $\psi$ [arg($\psi$) shown in the inset] are exhibited with $N=2000$, while corresponding resonance curves $N(|\alpha_0|^2)$ at different pumping rates $\eta_0=$0.2 (black), 0.4 (red), 0.7 (blue), 1.2 (green), and 2.2 (cyan) are shown in (c) for the fundamental mode and in (d) for the vortex mode. The red dots ``a" and ``b" in panels (c) and (d) correspond to states shown in (a) and (b). Solid (dashed) lines are for stable (unstable) modes. Other parameters are the same as Fig.~$\ref{fig:one}$. }
    \label{fig:two}
\end{figure}

The LDT introduced above occurs when the fundamental mode undergoes spatial localization. The density profile of the localized fundamental mode, $\psi_1$, is shown in Fig.~\ref{fig:two}(a) in the absence of interatomic interactions; its peak intensity, $\max|\psi_1|$, is indicated by the white point “a” in Fig.~\ref{fig:one}(d). This stationary solution, obtained for $N=2000$ atoms, lies on a branch (also referred to as a resonance curve~\cite{Reviewc2}) of the intracavity intensity $|\alpha_0|^2(N)$ at $\eta_0=2.2$, as displayed in Fig.~\ref{fig:two}(c) (red dot). In general, the branches $|\alpha_0|^2(N)$ exhibit qualitatively distinct behavior depending on the pumping rate. There two intervals separated by some critical value $\eta_{\rm cr}$ (which depends on other parameters of the system). For weak pumping, $\eta_0<\eta_{\rm cr}$, the curves $|\alpha_0|^2(N)$ are single-valued functions of $N$ and display a maximum at some intermediate value of $N$, whereas for strong pumping, $\eta_0>\eta_{\rm cr}$, three different numbers of photons can be supported by the same $N$, thus, indicating the regime of bistability~\cite{Ritter2009,Diver2014,Gil2026}. For the parameters used in the figure, the critical pumping strength determined numerically is $\eta_{\rm cr}\approx 0.21$.

Unlike conventional bistability~\cite{Reviewc2,Diver2014}, when $\eta_0>0.3$, the branches $|\alpha_0|^2(N)$ first undergo a significant slow-change region near $|\alpha_0|^2\sim 0.08$, which arises from the LDT, then rapidly increase to the top.  It is to be noted that what we show in Fig.~\ref{fig:two}(c) is for a typical cavity detuning $\Delta_0$, while the behavior described is generic.

The bistability of the fundamental solutions is observed also for other localized modes with more complex spatial distributions, including vortices. \rev{In analogy with Ref.~\cite{Ivanov2023}, the dihedral symmetry group $D_4$ of the moiré lattice imposes constraints on the maximum allowed vorticity of such solutions. According to the selection rules established in Refs.~\cite{Ferrando2005,Kartashov2005}, the maximum topological charge is one.} An example is shown in Fig.~\ref{fig:two} (b), (d), where the same number of atoms is used. Note that $\psi_{15, 16}$ are two-fold degenerate with the vorticity $\pm1$, as shown in the inset of Fig.~\ref{fig:one}(e). 
 
After obtaining the stationary solutions, their dynamical stability can be assessed by direct numerical integration of the time-dependent equations~(\ref{GPE}) over long propagation times (up to $t=5000$). We have examined the stability of the entire families of both the fundamental and vortex modes (using the Crank--Nicolson scheme with an initially added Gaussian noise perturbation); the corresponding results are presented in Fig.~\ref{fig:two}(c) and (d). We find that for $\eta_0<\eta_{\rm cr}$ all modes are dynamically stable (solid lines). In the bistable regime, $\eta_0>\eta_{\rm cr}$, the coexistence of two stable branches over the same range of $N$, which are connected through an unstable branch (dashed lines), indicates the bistable nature of the cavity-atom system.
 
\section{Solitons and vortices in incommensurate lattices below and above the LDT.}
\label{soliton}

The preceding analysis of modes in moiré lattices was conducted for BECs without interatomic interactions. In this section, we extend the analysis to a cavity-BEC coupled system with attractive interactions, i.e., with $g<0$, with particular emphasis on fundamental and vortex modes. \rev{Note that extending the study to $g>0$ or to states bifurcating from the extended modes above the ME is nontrivial due to several computational and conceptual challenges. In 2D, establishing the existence and stability of localized states in the presence of repulsive interactions requires substantially larger computational resources, particularly because the corresponding states are expected to become broader and therefore require larger computational domains. Furthermore, states above the ME are extended and highly sensitive to boundary conditions and to the relative orientation between the moiré lattice and the computational grid. Addressing these issues requires a dedicated investigation beyond the scope of the present work.}

As established above, in the linear regime ($N=0$), light-induced moir\'e lattices with a non-Pythagorean twist angle can support both delocalized and localized states, occurring below and above the LDT threshold, respectively. Based on prior studies ~\cite{Fu2020,Ivanov2023,Ivanov2025}, three distinct regimes can be identified: (i) a commensurate lattice, (ii) an incommensurate lattice below the localization–delocalization transition (LDT), and (iii) an incommensurate lattice above the LDT. Namely, in the first~\cite{Fleischer2003,Yang2003,Efremidis2003} and second cases, excitation of 2D solitons requires nonzero number of particles while in the last case the soliton branches can bifurcate from the linear modes, i.e., exist in the limit $N\rightarrow 0$~\cite{Fu2020,Ivanov2023,Ivanov2025}, if the lattice parameters are above the LDT limit.

\begin{figure}
    \centering
    \includegraphics[width=1\textwidth]{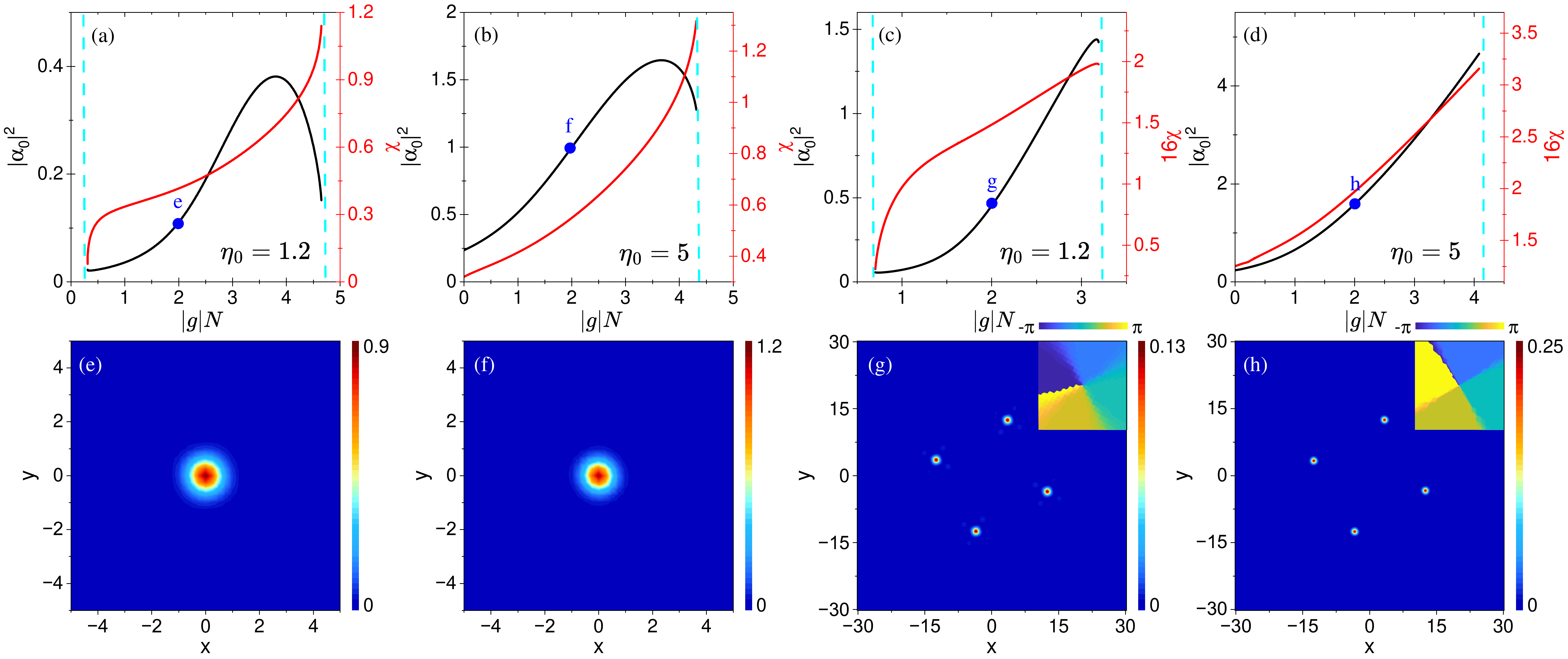}
    \caption{Panels (a) and (b) present the families of fundamental solitons (black curves) together with the corresponding IPRs (red curves). Panels (c) and (d) display the analogous soliton families and IPRs for vortex solitons. The values of $\eta_0$ used in each case are indicated in the respective panels. The underlying lattice is incommensurate, with $\theta=\pi/6$ (other lattice parameters are as in Fig.~\ref{fig:one}). The light-cyan vertical dashed lines (from left to right) mark the locations of $|g|N_b$ (when it exists) and $|g|N_u$, respectively. The solid blue markers denote representative soliton solutions at $|g|N=2$; their density profiles are shown in panels (e)–(h). For the vortex states, the associated phase distributions are provided in the corresponding insets.}
    \label{fig:three}
\end{figure}

First, in Fig.~\ref{fig:three} we compare the cases (ii) and (iii). The panels (a)-(d) display the dependencies of the photon numbers $|\alpha_0|^2$ and IPR of both fundamental and vortex solitons on the atom numbers $N$ at different pumping rates $\eta_0$. \rev{We find these solitons by numerically solving the discretized form of Eqs.~(\ref{GPEs}) and (\ref{alpha02}), where the derivatives are approximated using second-order central finite differences, and by employing a self-consistent iterative method~\cite{Reviewc2}.} The typical density and phase distributions of the solitons are presented in the inset panels of Fig.~\ref{fig:three}(e)-(h), corresponding to the labeled solid blue points in panels (a)-(d), respectively.

At relatively weak pumping, $\eta_0=1.2$, when the linear system is below the LDT occurring at $|\alpha_0|^2\sim0.08$, the fundamental solitons can exist only above the cutoff number of atoms $N_{\text{b}}\sim 310$ (the left cyan vertical dashed line), as Fig.~\ref{fig:three} (a) shows (the red line near $|g|N_{\text{b}}\sim 0.31$). Close to this threshold ($N\rightarrow N_{\text{b}}$), the photon number $|\alpha_0|^2$ (shown by the black line) tends to its linear limit $|\alpha_0|^2_{N=0}\sim 0.014$. The backaction becomes relatively weak, and cavity-mediated moir\'e lattices can no longer support localization states. In this interval, the IPR decreases sharply to zero. 

As $N$ increases, the soliton becomes progressively more localized due to the combined effects of the attractive atomic interactions assisted by the cavity-induced moiré lattice: now $|\alpha_0|^2$ grows with $N$. The enhanced localization [see the growing IPR in Fig.~\ref{fig:three} (a)] leads to a decrease in $I[\psi_1]$ in  Eq.~(\ref{I}) because of the localization of the density around a local minimum of $u(\br)$, which is zero for fundamental solitons. A typical density distribution of a fundamental soliton in this regime with $N=2000$ is shown in Fig.~\ref{fig:three}(e). Thus, the increase of $N$ and the decrease of $I[\psi_1]$ compete in determining the effective cavity shift $\Delta_0-NU_0I[\psi_1]$. At first, the increase in $N$ outweighs the reduction of $I[\psi_1]$, such that $NU_0I[\psi]$ continues to increase.  Upon further increasing $N$, the attractive interaction $|g|N$ becomes sufficiently strong that the soliton undergoes much stronger localization. Consequently, $I[\psi_1]$ decreases more rapidly, eventually outweighing the increase in $N$, and the product $NU_0I[\psi_1]$ starts to decrease. The intracavity photon number therefore reaches a maximum [for example, $|\alpha_0|^2\sim 0.38$ at $|g|N\sim3.7$ in the case shown in Fig.~\ref{fig:three}(a)], and subsequently decreases. In this regime, the localization of the soliton is increasingly dominated by the strong attractive atomic interaction, while the contribution of the cavity-mediated moiré lattice becomes weaker. 

The foregoing analysis is applicable only insofar as the soliton solution persists. Within the employed numerical scheme, the existence of the soliton was verified up to $|g|N_u\leq 4.65$ (right cyan vertical dashed line). For fundamental solitons, this condition implies $\Delta_0-NU_0I[\psi_1]>0$. In the vicinity of the upper threshold $N_u$ (i.e., as $N\to N_u$), the  IPR curve becomes nearly vertical [see Fig.~\ref{fig:three}(a) and Fig.~\ref{fig:four}(a)], which is indicative of the onset of collapse. For $N>N_u$, no fundamental-soliton solutions could be obtained numerically (using the current numerical approach). It is further noted that the threshold $N_u$ remains below the critical value associated with collapse in a homogeneous medium, namely the norm of the Townes soliton ($\approx 5.85$)~\cite{Coll1,Coll2}.

When the pumping rate is increased beyond the linear LDT threshold, specifically to $\eta_0=5$ (for which, in the linear regime, $|\alpha_0|_{N=0}^2=0.25>\eta_{\rm LDT}$), localized solutions exist already in the linear limit. Consequently, the fundamental-soliton family bifurcates from the corresponding linear localized eigenmode, as illustrated in Fig.~\ref{fig:three}(b). Notably, fundamental solitons exist without requiring a critical atom number, which constitutes an important characteristic of incommensurate moiré lattices~\cite{Fu2020,Ivanov2023}. 

As in the case $\eta_0=1.2$, an upper bound on the atom number is present; for the parameters considered here it is $|g|N_{\text{u}}\sim 4.3$, as dictated by the collapse condition [in Fig.~\ref{fig:three}(b), the lattice is deeper than that used in Fig.~\ref{fig:three}(a)]. A representative density profile of a fundamental soliton at $|g|N=2$ is shown in Fig.~\ref{fig:three}(f). We further find that the cavity-photon number $|\alpha_0|^2$ decreases rapidly as $N\to N_{\text{u}}$.

Next we turn to families of vortex solitons. One representative solution is indicated by the black curve in Fig.~\ref{fig:three}(c) for $\eta_0=1.2$ (i.e., $\eta_0<\eta_{\rm LDT}$). In this case, we plot $16\chi$ rather than the conventional IPR employed for fundamental solitons. This modification is justified by the fact that the vortex-soliton density profile is composed of four distinct, spatially localized peaks, as illustrated in Fig.~\ref{fig:three}(g) [see also Fig.~\ref{fig:three}(h) and Fig.~\ref{fig:four}(b)]. Accordingly, the effective IPR associated with an individual peak of the vortex soliton is more appropriately characterized by $16\chi$, instead of $\chi$ as defined in (\ref{IPR}).

Although the qualitative behavior of the vortex families is similar to that discussed in the preceding section for fundamental solitons (cf. panels (c) versus (a), and (d) versus (b) in Fig.~\ref{fig:three}), their quantitative characteristics differ. In particular, the maximal number of atoms that can be accommodated in a vortex solution is smaller, $|g|N_{\text{u}}\sim 3.15$. Moreover, this reduced particle number is distributed among four local density maxima; consequently, each hump in a stable vortex solution contains an atom number that is nearly five times smaller than the corresponding value in a fundamental soliton. Notably, the localization degree of each hump, characterized by $16\chi$, is approximately the same as in the fundamental-soliton case [cf the $16\chi$ of vortex solitons in panel (c) with it of fundamental solitons in panel (a)]. 

Concurrently, the cavity-field intensity required to sustain stable vortex solitons is significantly higher than that needed for the fundamental soliton. Specifically, in Fig.~\ref{fig:three}(c), $|\alpha_0|^2$ essentially reaches its maximal attainable value, $|\alpha_0|_{\max}^2=1.44$. Consequently, the intensity of the cavity field exhibits a strong dependence on the atomic spatial distribution within the cavity, which stems from the nonlocal interactions governed by the term $\Delta_0-NU_0I[\psi]<0$ in (\ref{alpha02}).  For $\eta_0=5$ (i.e., above the LDT) localized vortex solitons still exist in the linear limit $N=0$ (Fig.~\ref{fig:three} (d)). Examples of vortex solitons with $|g|N=2$ are shown in Fig.~\ref{fig:three} (g) and (h) for $\eta_0=1.2$ and $\eta_0$, respectively. 
 
All families of solitons and vortices shown in Fig.~\ref{fig:three} are stable except close vicinity of the lower threshold $N\rightarrow N_{\text{b}}$ when $\eta_0<\eta_{\rm LDT}$ (where the numerical analysis becomes inconclusive. The stability was checked by the direct simulation of the long-time propagation (up to $t=5000$) - a soliton was considered dynamically stable if it preserves its localized structure throughout the evolution despite the initial Gaussian noise perturbation.  

\section{Solitons and vortices in commensurate lattices.}
\label{sec:com}
 
Now we briefly consider solitons and vortices in commensurate moiré lattices (the case (i) mentioned above). Any incommensurate lattice can be approximated by a commensurate counterpart when the potential is restricted to a finite spatial domain (in our case determined by the size of the cavity). Reference~\cite{Fu2020} established, within the nonlinear Schr\"odinger (Gross–Pitaevskii) equation, that the principal distinction between commensurate and incommensurate configurations emerges in the vicinity of the linear limit: specifically, the commensurate case supports only extended Bloch-wave solutions.

\begin{figure}
    \centering
    \includegraphics[width=1\textwidth]{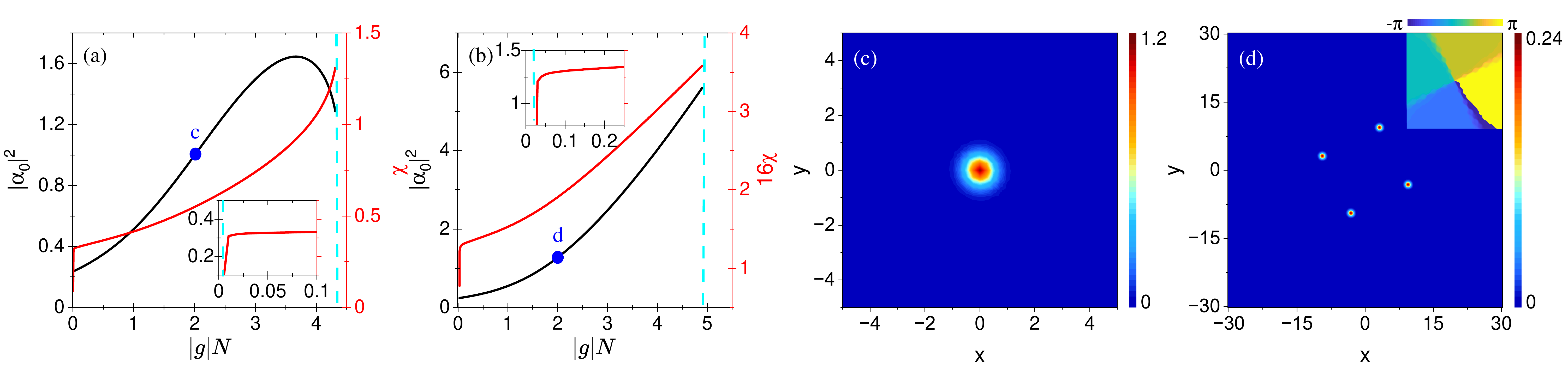}
    \caption{The families of (a) fundamental and (b) vortex solitons in a commensurate lattice [$\theta=\arctan(3/4)$, and other lattice parameters are the same as Fig.~\ref{fig:one}] with $\eta_0=5$.  Their zooms of IPR-N in the proximity of the linear limit are shown in the inset. The light cyan vertical dahsed lines from left to right are for $|g|N_b$ (if exist) and $|g|N_u$, respectively. Solid blue dots with labels ``c", ``d" correspond to solitons, whose density distributions are depicted in the panels (c) and (d) with $N=2000$, respectively, while the corresponding phase distribution of the vortex is shown in the inset. Other parameters are $ g=-10^{-3}$.}
    \label{fig:four}
\end{figure}

In the present setting, where the atomic field is coupled to the cavity field, we identify two qualitatively different regimes. First, when the system parameters lie below the respective MEs and, correspondingly, the linear limit does not sustain localized modes, the families of solutions in the commensurate [Fig.~\ref{fig:four} (a),(b)] and incommensurate [Fig.~\ref{fig:three} (a),(c)] limits are closely analogous. In both cases, localized modes exist only above a minimal particle-number threshold. Notably, in the commensurate case displayed in Fig.~\ref{fig:four}, the lower bound $N_{\text{u}}$ is close to zero, which is attributed to the deeper cavity-mediated moiré lattice.

Second, in the linear limit the commensurate configuration can differ substantially from the incommensurate one even at the same pump amplitude, $\eta_0=5$, provided that the system parameters exceed their LDT limits [cf. Fig.~\ref{fig:four} (a),(b) versus Fig.~\ref{fig:three} (b),(d)]. Finally, once nonlinear effects become significant, both the qualitative structure of the solution branches and the spatial profiles of the fundamental modes and vortex solitons become very similar across all cases; see the profiles in Fig.~\ref{fig:three} and Fig.~\ref{fig:four}.

\section{On excitation of vortex solitons}
\label{sec:vortex} 

Finally, we briefly consider the problem of dynamically exciting vortex states. In moir\'e potentials that are uncoupled from cavity modes, such excitation can be achieved by preparing appropriate superpositions of the linear eigenmodes within the relevant degenerate subspace~\cite{Ivanov2023}. However, this construction is, in a strict sense, not directly transferable to the nonlinear regime. In particular, when a BEC is loaded into an optical cavity, the excitation protocol becomes more demanding, since the coupled cavity field must also be driven into the appropriate mode to support the targeted vortex configuration.

To resolve the above constraints, we propose a protocol for selectively exciting the vortex mode which consists of two consecutive stages: (i) state preparation (formally $t<0$) and (ii) subsequent propagation (at $t>0$). During the preparation stage, four Gaussian-shaped BEC clouds are generated using locally harmonic trapping potentials at prescribed target positions. By applying a phase-imprinting method~\cite{Kevrekidis2004, White2014}, the required phase profile is imposed such that the resulting BEC order parameter $\psi_{\rm ini}$ is well approximated by
\begin{align}
    \psi_{\rm ini}=A_0\sum_{k=0}^{3}
    i^k\exp\left[-\frac{|\br-R(k\pi/2)\br_0|^2}{w^2}\right].
    \label{Gauss}
\end{align}
where the real parameters $A_{0}$ and $w$ are the amplitude and the width of the Gaussian wave packets, respectively, and $\br_{0}$ determines the position of the clouds, which are the same as the positions of the humps of the targeted vortex mode (denoted below as $\psi_{\rm v}$), for example, the one depicted in Fig.~\ref{fig:three}(g). \rev{The parameters in (\ref{Gauss}) are precisely controlled in the experiment and are selected to maximize the overlap (projection) of the prepared state $\psi_{\rm ini}$ with the target vortex mode $\psi_{\rm v}$. Numerical simulations (not shown) indicate that the proposed protocol remains efficient under modest parameter variations, including changes in $\eta_0$, $\theta$, and $N$.}

After preparing the initial state $\psi_{\rm ini}$ in a cavity in the absence of external pumping, at $t=0$ the cavity pumping rate is rapidly quenched from zero to the target value $\eta_0=1.2$ (corresponding to the cavity parameters of the desired vortex mode). Simultaneously, the external laser beams generating $V(\br)$ are switched on to establish the light-induced moir\'e lattice, while the harmonic trapping potentials used to prepare $\psi_{\rm ini}$ are switched off. The condensate is subsequently allowed to undergo free dynamical evolution.

\begin{figure}
    \centering
    \includegraphics[width=0.6\linewidth]{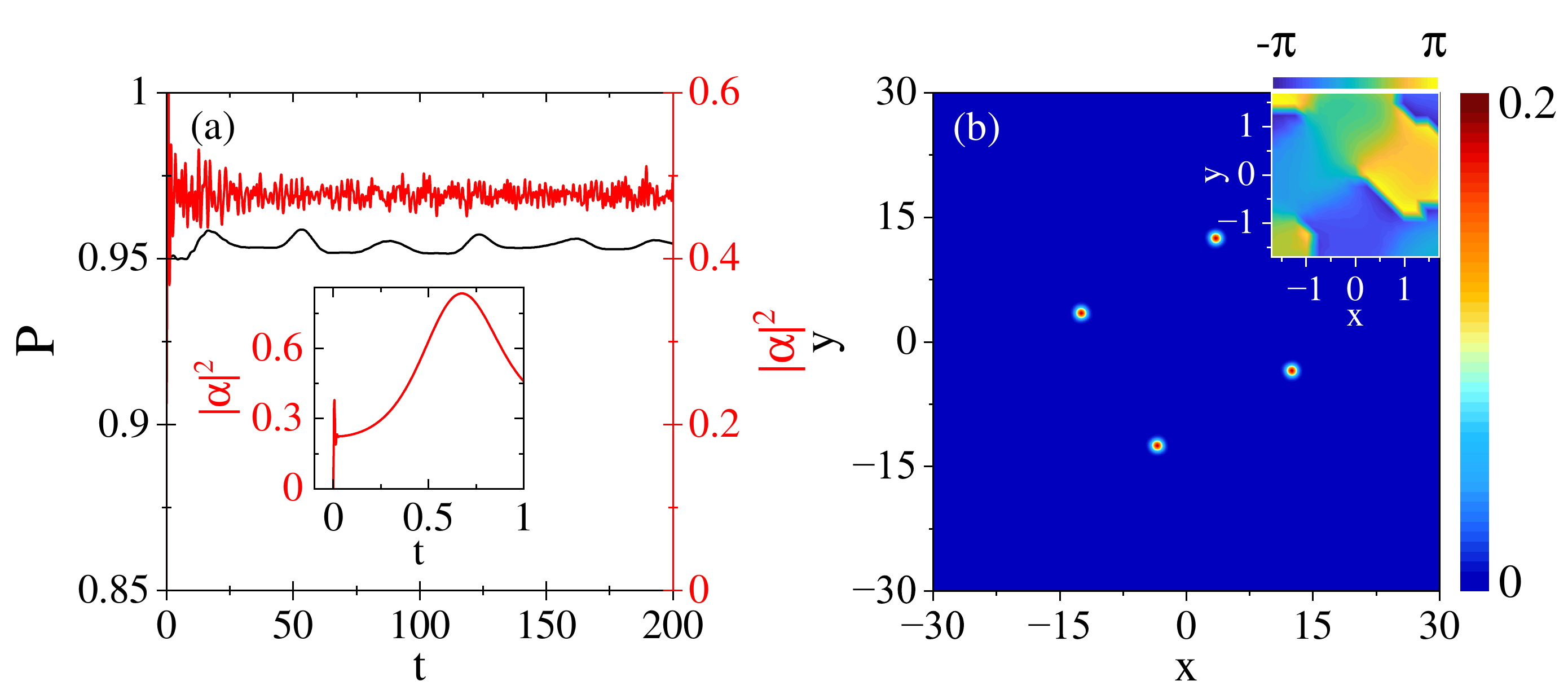}
    \caption{Excitation of the vortex states by propagation of the initial condition  (\ref{Gauss}) for $N=2000$ atoms in the incommensurate moiré lattice with $ \theta=\pi/6$ and the other lattice parameters are the same as Fig.~\ref{fig:one}.  (a) The evolution of the projection $P(t)$ defined in (\ref{proj}) (black line) and $|\alpha(t)|^2$ (red line). The insets zoom in $|\alpha(t)|^2$ close to $t=0$. The final density distribution and the corresponding phase are show in panel (b) and the inset, respectively. Here  we set $\eta_0=1.2$, $g=-10^{-3}$, $w=0.8$, $A_0=0.4$, and $\br_0=(3.43,12.51)$. 
    }
    \label{fig:five}
\end{figure}

To assess the feasibility of this procedure, we numerically simulated the initial state (\ref{Gauss}) with $|\alpha(t=0)|^2=0$ governed by the GPE (\ref{GPE}). The results are illustrated in Fig.~\ref{fig:five} with $g=-10^{-3}$. To quantify the agreement between the dynamically evolved state $\psi(\br,t)$ of BEC and the target vortex mode $\psi_{\rm v}$, we calculate the evolution of the projection
\begin{align}
\label{proj}
    P(t)=\left|\int_{S}\psi^*  (\br,t)\psi_{\text{v}}(\br) d\br\right|.
\end{align} 

As shown in Fig.~\ref{fig:five}(a), the evolution of the photon number $|\alpha(t)|^2$ can be divided into two stages: relaxation and stable oscillation. Noting that the initial condition $|\alpha(t=0)|^2=0$ does not match its target value $|\alpha_0|^2=0.5$ of $\psi_{\rm v}$, the cavity-field dynamics evolve.  However, from Eq.~(\ref{alpha}), the cavity-field relaxation occurs on a timescale $\tau_{\rm cav}\sim \kappa^{-1}$, which is much shorter than the characteristic atomic dynamics $\tau_{\rm at}\sim 1$ . For the parameters considered here, $\kappa=195$, establishing a clear timescale separation; thus, the dynamics of the cavity field follows the BEC approximation adiabatically. Therefore, after the cavity pump is switched on, we observe that $|\alpha|^2$ rapidly approaches its quasi-steady value for a quite short time which is less than 0.1 [also see the inset in Fig.~\ref{fig:five}(a)], while the BEC remains almost unchanged as indicated by the projection. After this relaxation stage, we found that the projection remains close to one for a sufficiently long time (up to $t=200$), and $|\alpha(t)|^2$ oscillates around its target value $|\alpha_0|^2=0.5$. At the final time ($t=200$), density distribution shown in Fig.~\ref{fig:five}(b) and the corresponding phase $\arg(\psi)$ still features the singularity in the vicinity of the center $\br=0$ as shown in the inset of Fig.~\ref{fig:five}(b) [noting that a smaller domain is shown for the phase]. This indicates that the vortex state can be dynamically excited in our cavity-BEC system, as well as the robustness of the proposed experimental scheme. 

\section{Conclution}
\label{conclution}

In this work, we have studied localization properties of the matter waves in two-dimensional moir\'e potentials induced by the combined action of the cavity field and external optical lattice. We have computed the parameters of the system (specifically, the pumping rate) at which the localization-delocalization transition occurs and established the mobility edge for the case of incommensurate moiré lattice. We investigated the bistability of localized fundamental and vortex modes. We also described the stability of the families of the solutions in case of attractive interactions (negative scattering lengths) for the number of atoms below the threshold at which critical collapse occurs. The studied solitons manifest enhanced stability. Thresholdless excitation of the nonlinear modes, which depends on whether the pumping rate is above or below LDT and also on whether the lattice is incommensurate or commensurate, is discussed. Our results were mainly focused on the two-dimensional fundamental soliton and on the vortex solitons. Finally, we have proposed a protocol for selectively exciting the targeted vortex modes in a Bose–Einstein condensate–cavity coupled system in the presence of the moiré potential.

\section*{Acknowledgments}

The work was supported by the Fundação para a Ciência e Tecnologia under the projects 2023.13176.PEX (DOI https://doi.org/10.54499/2023.13176.PEX) and    UID/00618/2025 (DOI https://doi.org/10.54499/UID/00618/2025), by the National Natural Science Foundation of China (NSFC) under Grants No. 12374247 and No. 11974235, as well as by the Shanghai Municipal Science and Technology Major Project (Grant No. 2019SHZDZX01-ZX04).

\printcredits

\end{document}